\documentclass[journal=jpcbfk,manuscript=article]{achemso}
\usepackage{longtable}
\usepackage{multirow}
\usepackage{amsmath}
\usepackage[usenames,dvipsnames]{color}
\usepackage{soul}
\usepackage{threeparttable}
\usepackage{xr}
\usepackage{graphicx}
\usepackage{amsmath,amssymb}
\usepackage{caption}
\usepackage{color}
\usepackage[table]{xcolor}
\usepackage{dcolumn}
\usepackage{bm}
\usepackage{float}
\usepackage{subcaption}
\usepackage{textcomp} \usepackage{url} \usepackage[normalem]{ulem}
\usepackage{comment}

 \usepackage{microtype}
\usepackage{etoolbox}

\usepackage[unicode=true, bookmarks=true, bookmarksnumbered=true,
  bookmarksopen=true, bookmarksopenlevel=2, breaklinks=false,
  pdfborder={0 0 1}, backref=false, colorlinks=true, hidelinks
]{hyperref}

\SectionNumbersOn

\author{Mitradip Das} \affiliation[University of Basel]{Department of
  Chemistry, University of Basel, Klingelbergstrasse 80, CH-4056
  Basel, Switzerland.}  \altaffiliation{These authors contributed
  equally} \author{Cangtao Yin} \affiliation[University of
  Basel]{Department of Chemistry, University of Basel,
  Klingelbergstrasse 80, CH-4056 Basel, Switzerland.}
\altaffiliation{These authors contributed equally} \author{Markus
  Meuwly} \affiliation[University of Basel]{Department of Chemistry,
  University of Basel, Klingelbergstrasse 80, CH-4056 Basel,
  Switzerland.}  \email{m.meuwly@unibas.ch}

\title{Quantum Chemical Diagnostics for Reactive Atmospheric
  Intermediates}

\begin{document}

\date{\today}

\begin{abstract}
Diagnostics to assess the single- or multi-reference character along
entire reaction pathways are analyzed for four different Criegee
Intermediates (CIs). The $T_1$, $D_1$, and $D_2$ amplitudes are found
to change gradually across intermediates and transition states,
indicating a continuous transition between single-reference (SR) and
MR character. Comparisons of CCSD(T) and CASPT2 reaction energetics
show generally good agreement, although deviations occur for specific
pathways and CASPT2 results depend on the choice of active
space. These findings highlight the challenges of generating
consistent high-level reference data across entire reaction
pathways. For machine-learned PESs, the computational demands of MR
methods and the difficulties of training neural networks directly on
MR data motivate an alternative strategy: starting from an SR-based
PES and incorporating MR effects through transfer learning. Overall,
combining electronic-structure diagnostics with targeted MR
calculations offers a practical approach to describing reactive PESs,
employing SR methods wherever adequate and MR treatments where
necessary.
\end{abstract}

\section{Introduction}
With increasing computational resources it has become possible to
investigate entire chemical reaction pathways beyond the conventional
characterization of local and global minima and the transition states
connecting them.\cite{unke:2021,MM.rev:2021,MM.charmm:2024}
Specifically, full-dimensional reactive machine-learning-based
potential energy surfaces (ML-PESs), trained on high-level
electronic-structure data, can be employed in molecular dynamics (MD)
simulations to determine product state distributions, branching
ratios, kinetic parameters, and other properties of
interest.\cite{Wu2023,Yin2023} Such simulations often visit states and
conformations that are best described by either single- or
multi-reference (SR, MR) methods from the perspective of electronic
structure calculations. Since the majority of ML-PESs are based on
such reference data, assessing the SR vs. MR character of
configurations used for training the models is particularly
relevant.\\

\noindent
Earth's atmosphere, composed primarily of nitrogen and oxygen, also
contains trace species, including CO, CO$_2$, alkenes, volatile
organic compounds (VOCs), and radicals, that contribute to its
chemical complexity.\cite{atmospheric_chem_book_hecken} VOCs from
biogenic and anthropogenic sources react with atmospheric oxidants,
including O$_3$, and their ozonolysis can generate Criegee
intermediates (CIs), a topical class of carbonyl oxides for which
multireference (MR) effects have repeatedly been
highlighted.\cite{stanton:2015,MM.h2coo:2024} Several full-dimensional
reactive potential energy surfaces (PESs) have recently been developed
for these systems.\cite{MM.criegee:2021,Wu2023,MM.cf3:2026}\\

\noindent
The electronic structure of CIs reflects an interplay between
zwitterionic (R$_2$C=O$^{+}$--O$^{-}$) and biradical configurations,
with unpaired electron density distributed over the C--O--O
moiety.\cite{nakajima:2013,miliordos:2016,mazarei:2022} Microwave
spectroscopy of CH$_2$OO revealed a short C--O and comparatively long
O--O bond, consistent with a predominantly zwitterionic, closed-shell
singlet ground state, whereas its lowest triplet state exhibits
pronounced biradical
character.\cite{nakajima:2013,miliordos:2016,mazarei:2022} The degree
of MR character can vary between electronic states, conformations, and
along reaction coordinates, influencing reaction pathways and product
formation. Consequently, while single-reference (SR) methods are often
adequate for ground-state structures and reactivity, using MR approaches
such as CASSCF and CASPT2 can become important when significant
electronic-state mixing occurs.\cite{mazarei:2022,kuwata:2024}\\

\noindent
The variation of MR character along reaction pathways, which may
involve numerous intermediates and transition states, poses challenges
for selecting appropriate electronic-structure methods. Different
regions of the PES may best be described by SR- or MR-treatments,
making suitable diagnostics essential for assessing their
applicability.\cite{matito:2024,matito:2025} Although SR methods,
particularly coupled-cluster approaches such as CCSD(T), have
successfully described CI energetics and reactivity, their reliability
can depend strongly on molecular geometry and the region of the PES
considered.\cite{yin2024revealing} A systematic comparison of SR and
MR methods, supported by suitable diagnostics is therefore needed to
establish the reliability of high-level reference calculations across
the relevant configurational space.\cite{lee:1989,janssen:1998}\\

\noindent
Since training stable ML-PESs requires sufficiently diverse structures
for all basins and regions accessible to the dynamics, the
conformations contained in the data sets can be heavily
distorted. Such structures are prone to develop multi-reference
character despite the fact that the corresponding minimized structure
is dominated by a single electronic configuration. Thus, assessing the
applicability of SR approaches requires systematic comparisons with MR
methods, complemented by analysis of suitable diagnostics. These
include but are not limited to the $T_1$, $D_1$, or $D_2$ diagnostics,
natural orbital occupation numbers, or the weights of the leading
electronic configurations.\cite{lee:1989,janssen:1998} Such an
analysis is essential for identifying regions of configuration space
where a MR treatment becomes necessary and for establishing reliable
yet computationally efficient electronic-structure protocols for
describing the global PESs and reaction dynamics of Criegee
intermediates.\\

\noindent
The present work aims at quantifying several typically employed
diagnostics for a number of Criegee-intermediates. For the systems
considered - CH$_2$OO,\cite{MM.h2coo:2024,MM.h2coo:2025,MM.h2coo:2026}
{\it
  syn-/anti-}CH$_3$CHOO,\cite{MM.criegee:2021,MM.criegee:2023,MM.anti:2026}
and $anti$-CF$_3$CHOO\cite{MM.cf3:2026} - comprehensive ML-PESs are
available which allow to probe and analyze not only minimized
reactant, intermediate and transition state structures, but also to
generate perturbed structures. First, the Methods are summarized. This
is followed by an analysis of the first reaction step for all 4
systems considered. Next, the dependence of the energetics on the
definition of the active space is assessed. Then, the diagnostics for
the first reactive steps are analyzed. Finally, MR-indicators are
followed for the entire reaction pathway for $anti$-CH$_3$CHOO.\\

\section{Methods}

\subsection{Electronic Structure Calculations}
Multireference methods such as CASPT2 and MRCI typically involve two
steps. First, a complete active space self-consistent field (CASSCF)
calculation is carried out, followed by the respective treatment of
dynamic electron correlation, either through second-order perturbation
theory (CASPT2) or a configuration interaction expansion (MRCI). The
initial CASSCF step requires the definition of an active orbital
space, comprising a specified number of molecular orbitals $n$ within
which a given number of electrons $m$ are allowed to interact. Such a
CASSCF($m$e,$n$o) calculation uses a subspace of all possible
electronic configurations that can be constructed by distributing all
electrons among all molecular orbitals for a given basis set - i.e., a
full-CI treatment - which provides the exact solution of the
electronic Schr\"odinger equation within that basis.\\

\noindent
In the present work, MR calculations were performed using the
second-order multireference perturbation theory (CASPT2)
approach. Different active spaces were considered to investigate the
influence of the active-space selection on the calculated relative
energies. All electronic structure calculations were performed using tha aug-cc-pVTZ basis set and the
Molpro\cite{molpro:2020} package.\\

\subsection{Diagnostics}
The $T_1$, $D_1$, and $D_2$ diagnostics are widely used to assess the
suitability of SR coupled-cluster methods for electronic structures
exhibiting potentially significant nondynamical (static) electron
correlation. All three quantities are derived from the excitation
amplitudes of the coupled-cluster wavefunction,
$|\Psi_{\mathrm{CC}}\rangle = \exp(\hat{T})|\Phi_0\rangle$, where
$\hat{T} = \hat{T}_1 + \hat{T}_2 + \cdots$, and $\hat{T}_1$ and
$\hat{T}_2$ describe single and double excitations relative to the
reference determinant $|\Phi_0\rangle$. The $T_1$
diagnostic\cite{lee:1989} measures the Euclidean norm of the
single-excitation amplitudes normalized by the number of correlated
electrons, $N_{\mathrm{corr}}$, whereas the $D_1$
diagnostic\cite{janssen:1998} reports on their largest singular
value. The $D_2$ diagnostic extends the latter approach to the
double-excitation amplitudes.\cite{nielsen:1999} Their definitions are
\begin{equation}
\begin{aligned}
T_1 &=
\frac{1}{\sqrt{N_{\mathrm{corr}}}}
\left(\sum_{ia}|t_i^a|^2\right)^{1/2},\\[6pt]
D_1 &=
\|\mathbf{T}_1\|_2
=
\sqrt{\lambda_{\max}
\left(\mathbf{T}_1\mathbf{T}_1^\dagger\right)},\\[6pt]
D_2 &=
\|\mathbf{T}_2\|_2
=
\sqrt{\lambda_{\max}
\left(\mathbf{T}_2\mathbf{T}_2^\dagger\right)}.
\end{aligned}
\label{eq:cc_diagnostics}
\end{equation}
Here, $\mathbf{T}_1$ and $\mathbf{T}_2$ are the matrices of single- and double-excitation amplitudes ($t_i^a$, $t_{ij}^{ab}$), and $i,j$ and $a,b$ denote occupied and virtual spin orbitals,
respectively; $\lambda_{\max}$ denotes the largest eigenvalue of the corresponding
positive-semidefinite matrix. Unlike $T_1$, which averages the
magnitude of single-excitation amplitudes over the correlated
electrons and may therefore underestimate localized MR-effects in
larger systems, $D_1$ identifies the largest collective
single-excitation contribution and is size-intensive. Nevertheless,
both diagnostics depend on single-excitation amplitudes and are
consequently sensitive to orbital relaxation and the choice of
reference orbitals. In contrast, $D_2$ probes double excitations
directly and can therefore reveal substantial static correlation that
is not apparent from the singles-based diagnostics.\\

\noindent
For closed-shell main-group molecules, empirical thresholds $T_1 = 0.02$, $D_1 = 0.05$, and $D_2=0.18$ are commonly
employed to distinguish SR- from MR-problems, although these values are not universally transferable,
particularly to open-shell
systems.\cite{lee:1989,janssen:1998,nielsen:1999,matito:2025} Elevated
diagnostic values should therefore be interpreted as indications of
potentially significant MR-character rather than definitive evidence
that single-reference coupled-cluster calculations are inaccurate. In
particular, a recent comprehensive assessment emphasizes that
maximum-based diagnostics such as $D_2$ provide complementary
information to singles-based measures and can be more sensitive to
localized nondynamical correlation.\cite{matito:2025} The $T_1$, $D_1$
and $D_2$ diagnostics were computed with the Molpro quantum chemistry
package.\cite{molpro:2020}\\

\noindent
In addition to the amplitude-based diagnostics, analysis of natural
orbitals was also used as indicators of MR
character.\cite{matito:2024} These can be obtained from diagonalizing
the one-particle reduced density matrix
$\gamma(x,x')$.\cite{lowdin:1955, szabo-book} by solving the
eigenvalue problem
\begin{equation}
    \int \gamma(x,x')\phi_i(x')dx = n_i\phi_i(x)
    \label{eqn:no}
\end{equation}
In equation \ref{eqn:no}, $\phi_i(x)$ and $n_i$ denote the natural
orbital and the corresponding occupancy, respectively. Two natural
orbitals, HONO (highest occupied natural orbital) and LUNO (lowest
unoccupied natural orbital) are of particular interest since their
deviation from 2 and 0, respectively, indicates MR character. HONO and
LUNO occupancies, as implemented in PySCF, \cite{pyscf.1:2018,
  pyscf.2:2020, pyscf.3:2026} were used as additional MR indicators,
along with $T_1$, $D_1$ and $D_2$ diagnostics.\\

\subsection{Generating Structural Ensembles}
For the first reaction step, an ensemble comprising 200 structures was generated for each
optimized geometry by independently displacing each Cartesian
coordinate with random Gaussian noise (standard deviation of 0.1 Å). Structures with relative energies above 100 kcal/mol were excluded
from the analysis due to their highly distorted geometries.

\section{Results}

\subsection{Energetics for the First Reaction Step}
The four systems considered here follow two different reaction
routes. The first step for CH$_2$OO, $anti$-CF$_3$CHOO and
$anti$-CH$_3$CHOO is a cyclization reaction whereby the terminal
oxygen atom binds to the carbon atom to form a 3-membered COO-ring,
leading to the corresponding dioxirane product. On the other hand, for
$syn$-CH$_3$CHOO, the first step is a hydrogen transfer (HT) between
the -CH$_3$ group and the terminal oxygen, which yields
vinylhydroxyperoxide.\\

\noindent
Table \ref{tab:reaction_energies} reveals distinct differences for the
three computational methods and the two types of reactions. For the
COO-ring-closure (CH$_2$OO, $anti$-CF$_3$CHOO and $anti$-CH$_3$CHOO),
MP2 predicts higher reaction barriers and increased exothermicity
compared with CCSD(T) and CASPT2. Specifically, the MP2 barriers
exceed the CCSD(T) values by 4.7, 7.8 and 2.7 kcal/mol, respectively,
while the corresponding reaction energies are more negative by 4.9,
2.3 and 6.0 kcal/mol. Compared with CASPT2, MP2 overestimates the
barriers by 3.4, 4.2 and 2.2 kcal/mol and the energy release by 5.5,
7.0 and 5.3 kcal/mol, respectively. For CH$_2$OO and $anti$-CH$_3$CHOO
the reaction energies at the CCSD(T) and CASPT2 levels agree to within
0.6 and 0.7 kcal/mol, but the discrepancy increases to 4.7 kcal/mol
for $anti$-CF$_3$CHOO. The predicted reaction barriers differ by 1.3,
3.6 and 0.5 kcal/mol for CH$_2$OO, $anti$-CF$_3$CHOO and
$anti$-CH$_3$CHOO, respectively. Accounting for zero-point
vibrational energy (ZPVE) will further affect these differences. But
any ``agreement'' between two of the methods considered here for a
given system would be due to compensation of errors. Hence,
contributions due to ZPVE are not considered in the following.\\

\begin{table}[H]
\centering
\caption{Reaction barriers and energies (kcal/mol) for the first step
  (see text) calculated at the MP2, CCSD(T), and CASPT2 levels of
  theory with the aug-cc-pVTZ basis set. All geometries were optimized
  at MP2/aug-cc-pVTZ, except for CH$_2$OO/CCSD(T)$^*$, for which the
  geometry was optimized at the CCSD(T) level. The CASPT2 calculations
  employed the largest active spaces computationally feasible for each
  system: (12e,11o) for CH$_2$OO, $anti$-CH$_3$CHOO, and
  $syn$-CH$_3$CHOO, (10e,9o) for $anti$-CF$_3$CHOO.}
\label{tab:reaction_energies}
\begin{tabular}{llcc}
\hline
Species & Theory & Barrier & Reaction energy \\
\hline
\multirow{3}{*}{CH$_2$OO}
 & MP2      & 23.8 & --32.5 \\
 & CCSD(T)  & 19.1 & --27.6 \\
 & CCSD(T)$^*$ & 19.7 & --26.3 \\
 & CASPT2   & 20.4 & --27.0 \\
\hline
\multirow{3}{*}{$anti$-CF$_3$CHOO}
 & MP2      & 25.1 & --35.9 \\
 & CCSD(T)  & 17.3 & --33.6 \\
 & CASPT2   & 20.9 & --28.9 \\
\hline
\multirow{3}{*}{$anti$-CH$_3$CHOO}
 & MP2      & 19.1 & --33.5 \\
 & CCSD(T)  & 16.4 & --27.5 \\
 & CASPT2   & 16.9 & --28.2 \\
\hline
\multirow{3}{*}{$syn$-CH$_3$CHOO}
 & MP2      & 14.9 & --22.5 \\
 & CCSD(T)  & 18.3 & --19.7 \\
 & CASPT2   & 17.1 & --21.8 \\
\hline
\end{tabular}
\end{table}

\noindent
In contrast, for the 1,4-hydrogen-transfer reaction of
$syn$-CH$_3$CHOO, MP2 substantially underestimates the reaction
barrier, predicting values 3.4 kcal/mol and 2.2 kcal/mol below the
CCSD(T) and CASPT2 results, respectively. The reaction
energy is also more negative than those obtained with CCSD(T) and
CASPT2 by 2.8 and 0.7 kcal/mol. Results from CCSD(T) and CASPT2
calculations differ by 1.2 kcal/mol and 2.1 kcal/mol for the barrier
and reaction energy, respectively. These results indicate that the
utility of using computationally more efficient MP2 methods depends on
the reaction pathway: the method tends to overestimate the barriers
for COO-ring closure but underestimates the barrier for hydrogen
transfer. CCSD(T) and CASPT2 are in closer agreement for the
hydrogen-transfer reaction, whereas their differences are more
pronounced for the COO-ring-closure reactions, particularly in the
predicted reaction energies for $anti$-CF$_3$CHOO.\\

\subsection{Dependence on Definition of Active Space}
The number of determinants in the CI expansion grows combinatorially
with the number of electrons and orbitals. As an example, in a
CAS($m$e,$n$o) space with an even number of electrons and equal
numbers of $\alpha$ and $\beta$ electrons, the number of Slater
determinants is $N_{\mathrm{det}} = \binom{n}{m/2}^{2}$. Consequently,
the computational cost of conventional CASSCF calculations increases
rapidly with the size of the active space (AS), making even moderately
large active spaces computationally demanding.\cite{roos1980complete}
This dependence on the active space is not directly related to the
size of the molecule considered. Increasing the number of atoms
generally increases the number of electrons and molecular orbitals,
and hence the computational effort associated with the electronic
structure calculation. However, provided that the active space remains
unchanged, the dimension of the CASSCF-CI expansion does not
necessarily increase with molecular size. Instead, the additional
inactive and external orbitals primarily increase the cost of orbital
optimization and, particularly, of the subsequent treatment of dynamic
correlation at the MRCI or CASPT2 level, respectively. Thus, the
practical feasibility of MR calculations depends both on the size of
the active space required to describe the relevant electronic
structure and on the overall size of the molecular system.\\

\begin{table}[h!]
\centering
\caption{Dependence of reaction barriers and energies on the size of
  the active space used in the CASSCF calculations, followed by CASPT2
  calculations using the same active space. All reported results are
  from the CASPT2 calculations.}
\label{tab:active_space}
\begin{tabular}{cccc}
\hline
Species & Active Space & Barrier & Reaction energy \\
\hline
\multirow{5}{*}{CH$_2$OO}
 & (6e,6o)   & 23.4 & --22.3 \\
 & (8e,8o)   & 21.0 & --26.0 \\
 & (10e,9o)  & 20.6 & --26.0 \\
 & (10e,10o) & 20.8 & --27.0 \\
 & (12e,11o) & 20.4 & --27.0 \\
\hline
\multirow{3}{*}{$anti$-CF$_3$CHOO}
 & (6e,6o)   & 22.5 & --26.0 \\
 & (8e,8o)   & 19.2 & --30.5 \\
 & (10e,9o)  & 20.9 & --28.9 \\
\hline
\multirow{5}{*}{$anti$-CH$_3$CHOO}
 & (6e,6o)   & 18.7 & --26.8 \\
 & (8e,8o)   & 18.1 & --26.7 \\
 & (10e,9o)  & 16.7 & --26.6 \\
 & (10e,10o) & 20.6 & --24.8 \\
 & (12e,11o) & 16.9 & --28.2 \\
\hline
\multirow{5}{*}{$syn$-CH$_3$CHOO}
 & (6e,6o)   & 20.4 & --18.4 \\
 & (8e,8o)   & 18.1 & --21.0 \\
 & (10e,9o)  & 18.6 & --19.9 \\
 & (10e,10o) & 17.4 & --21.4 \\
 & (12e,11o) & 17.1 & --21.8 \\
\hline
\end{tabular}
\end{table}

\noindent
For CH$_2$OO and $syn$-CH$_3$CHOO, the results indicate that increasing
the AS converges the barrier height from above. Similarly, the
reaction energies for the two molecules decrease with increasing
AS. For the two systems a CAS(10,10) appears sufficient for
calculations converged with respect to the active space. In contrast,
the results for $anti$-CF$_3$CHOO and $anti$-CH$_3$CHOO exhibit a
stronger dependence on the choice of the AS. There is no apparent
convergence for the ASs considered, for which computations are
currently feasible. Due to the larger number of electrons of F-
compared with H-atoms, $anti$-CF$_3$CHOO allows only CAS(10,9)
compared with CAS(12,11) for the other three cases. Even if the active
space and the number of electrons could be increased by 1 each, it
would be difficult to establish and convincingly demonstrate
convergence of the results for the three structures considered for
$anti$-CF$_3$CHOO.\\

\begin{figure}[h!]
    \centering \includegraphics[width=\linewidth]{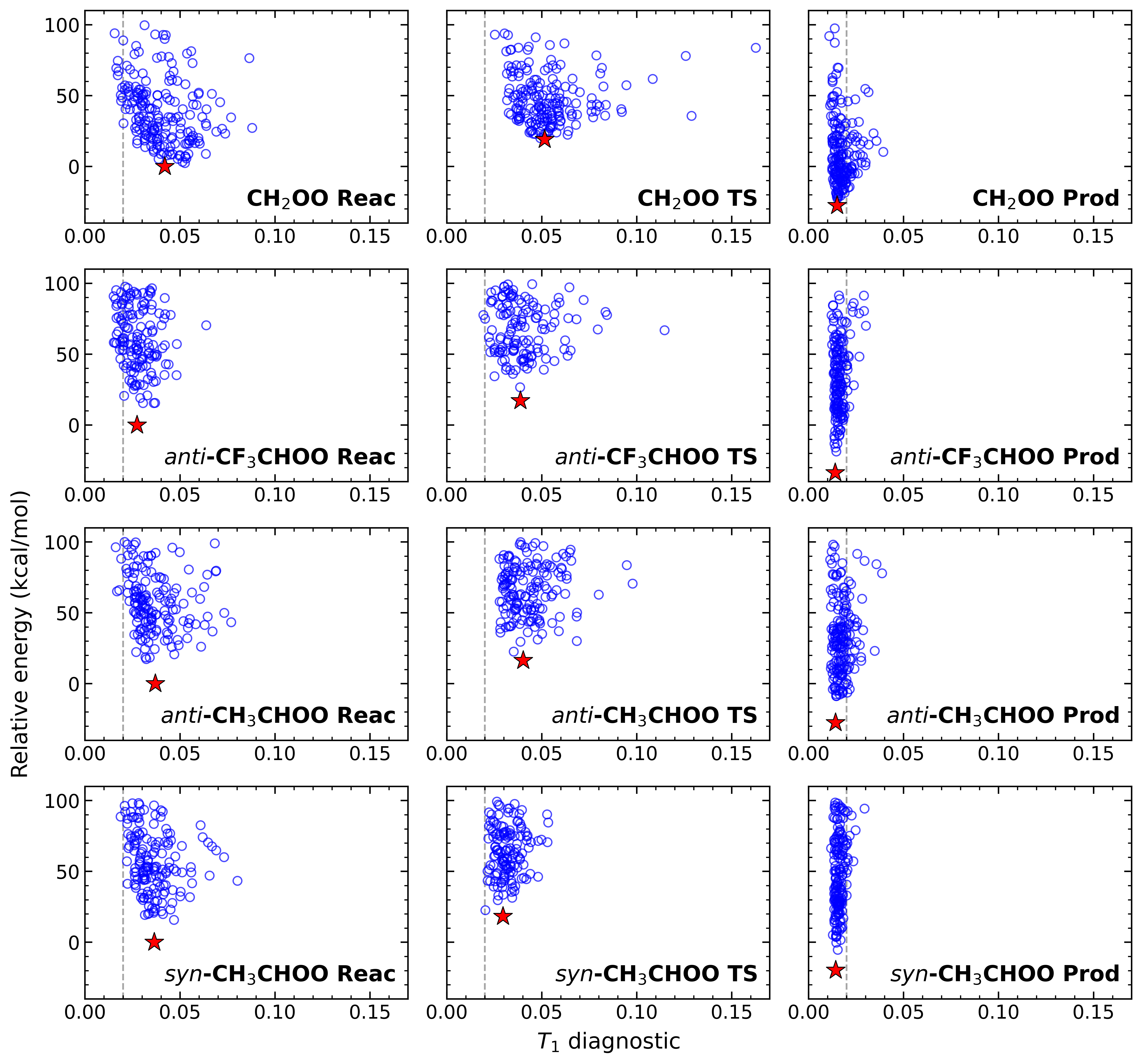}
    \caption{$T_1$ diagnostics versus total energy relative to the
      optimized reactant state: R (left), TS (middle), and P(right)
      for CH$_2$OO, $anti$-CF$_3$CHOO, $anti$-CH$_3$CHOO, and
      $syn$-CH$_3$CHOO (top to bottom).  The red stars are for the
      optimized structures and the open blue circles represent
      structures from an MD-ensemble (see text) with relative energies
      within 100 kcal mol$^{-1}$ of the optimized R structure. The
      vertical dashed gray line marks the threshold value $T_1 =
      0.02$, above which MR-character is
      expected.\cite{lee:1989}}
    \label{fig:T1_energy}
\end{figure}

\subsection{Diagnostics for Stationary and Transition States}
\begin{figure}[h!]
    \centering
    \includegraphics[width=\linewidth]{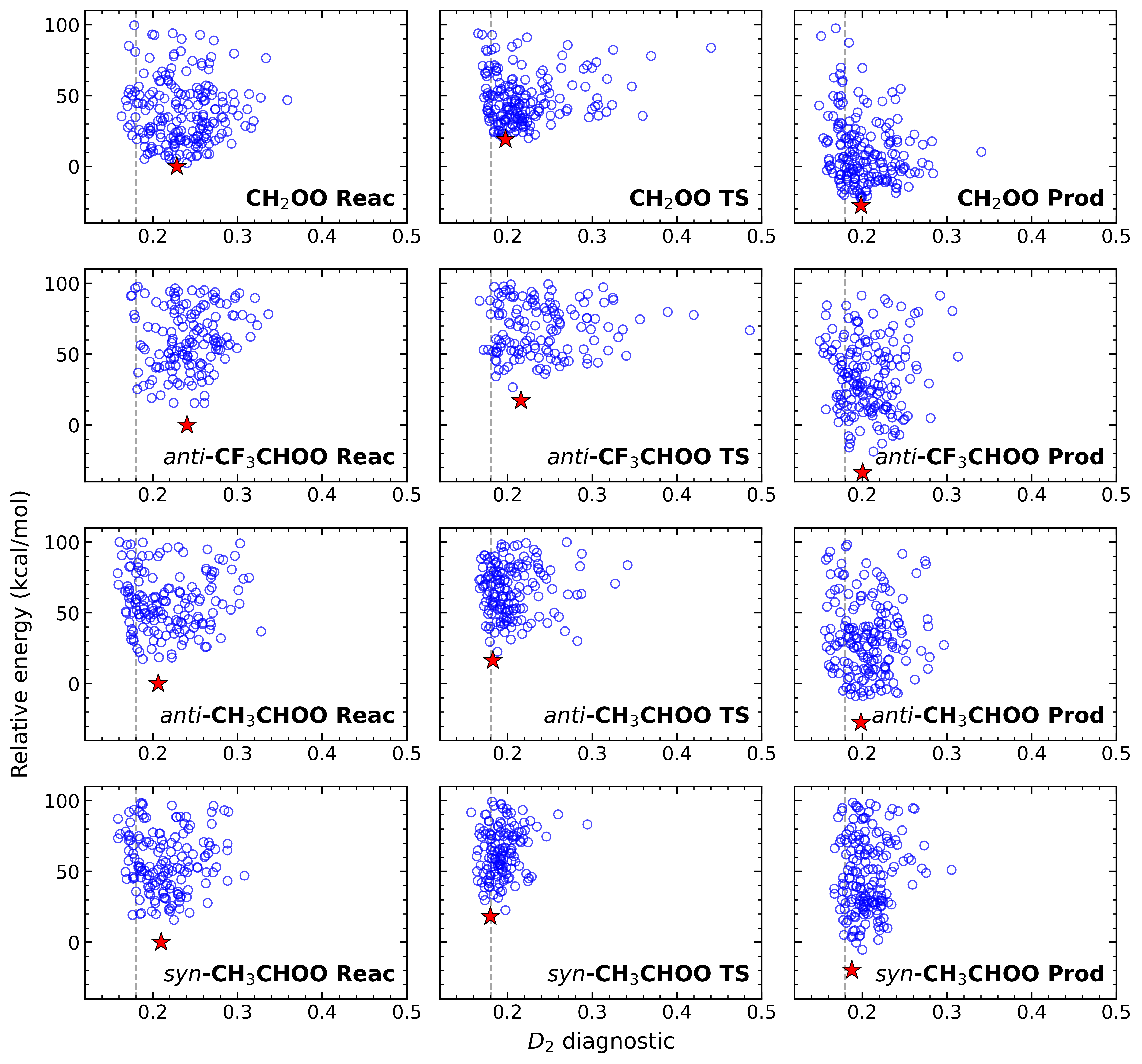}
    \caption{$D_2$ diagnostics versus total energy relative to the
      optimized reactant state: R (left), TS (middle), and P(right)
      for CH$_2$OO, $anti$-CF$_3$CHOO, $anti$-CH$_3$CHOO, and
      $syn$-CH$_3$CHOO (top to bottom).  The red stars are for the
      optimized structures and the open blue circles represent
      structures from an MD-ensemble (see text) with relative energies
      within 100 kcal mol$^{-1}$ of the optimized R structure. The
      vertical dashed gray line marks the threshold value $D_2 =
      0.18$, above which pronounced MR-character is
      expected.\cite{nielsen:1999}}
    \label{fig:D2_energy}
\end{figure}

Next, the $T_1$, $D_1$, and $D_2$ diagnostics for the four systems
and the three geometries involved in the first chemical step are
considered, see Table \ref{tab:ccsdt_diagnostics} and red stars in
Figures \ref{fig:T1_energy}, \ref{sifig:D1_energy}, and
\ref{fig:D2_energy}. Applying ``standard'' thresholds to the three
diagnostics indicating the need for MR-treatments, namely $T_1 =
0.02$,\cite{lee:1989} $D_1 = 0.05$,\cite{janssen:1998} and $D_2 =
0.18$,\cite{nielsen:1999} leads to the following pattern. The
reactants and TSs are MR in nature for all three diagnostics, whereas
for the products $T_1$ and $D_1$ characterize it as SR but $D_2$ as
MR.\\

\begin{table}[h!]
\centering
\caption{The $T_1$, $D_1$, and $D_2$ diagnostics calculated at the
  CCSD(T)/aug-cc-pVTZ level of theory. The single values correspond to
  the respective minimized structures, while the values in brackets
  indicate the minimum–maximum ranges obtained from ensembles
  containing 200 structures for each species and state. The structures
  with relative energies above 100 kcal/mol are excluded from the
  analysis because they exhibit highly twisted geometries.}
\label{tab:ccsdt_diagnostics}
\begin{tabular}{llccc}
\hline
Species & Structure & $T_1$ & $D_1$ & $D_2$ \\
\hline
\multirow{3}{*}{CH$_2$OO}
 & Reactant & 0.042 [0.016,0.088] & 0.169 [0.040,0.366] & 0.228 [0.163,0.359] \\
 & TS       & 0.051 [0.025,0.163] & 0.208 [0.085,0.674] & 0.198 [0.165,0.440] \\
 & Product  & 0.015 [0.011,0.039] & 0.036 [0.025,0.134] & 0.199 [0.149,0.341] \\
\hline
\multirow{3}{*}{$anti$-CF$_3$CHOO}
 & Reactant & 0.027 [0.015,0.064] & 0.157 [0.047,0.397] & 0.240 [0.174,0.336] \\
 & TS       & 0.039 [0.019,0.115] & 0.234 [0.096,0.728] & 0.216 [0.167,0.486] \\
 & Product  & 0.014 [0.012,0.030] & 0.040 [0.035,0.145] & 0.201 [0.150,0.313] \\
\hline
\multirow{3}{*}{$anti$-CH$_3$CHOO}
 & Reactant & 0.037 [0.016,0.077] & 0.171 [0.048,0.368] & 0.206 [0.159,0.328] \\
 & TS       & 0.040 [0.028,0.098] & 0.184 [0.102,0.473] & 0.183 [0.167,0.342] \\
 & Product  & 0.014 [0.011,0.039] & 0.036 [0.027,0.144] & 0.198 [0.156,0.297] \\
\hline
\multirow{3}{*}{$syn$-CH$_3$CHOO}
 & Reactant & 0.036 [0.019,0.080] & 0.168 [0.074,0.382] & 0.210 [0.159,0.308] \\
 & TS       & 0.030 [0.020,0.053] & 0.131 [0.077,0.251] & 0.180 [0.157,0.294] \\
 & Product  & 0.014 [0.012,0.030] & 0.039 [0.034,0.116] & 0.188 [0.167,0.305] \\
\hline
\end{tabular}
\end{table}

\subsection{Diagnostics for Perturbed Structures}
The analysis of the 200 geometries sampled for each of the reference
structures (R, TS, P) probes the dependence of the three diagnostics
on molecular geometry. In particular, the broad distributions of $D_1$
and $D_2$ indicate that configurations perturbed away from the corresponding reference structure exhibit substantially larger diagnostics than the corresponding
optimized structures. This suggests that enhanced MR character may
also arise in regions of the configurational space explored during
molecular dynamics, even when the diagnostics for the optimized structures indicate that a SR-treatement should be adequate. Taken together, these
observations warrant caution when interpreting CCSD(T) energies,
particularly for the COO-ring-closure pathways and dynamically sampled
configurations, and further motivate comparison with the CASPT2
results.\\

\subsection{Comparison of the Diagnostics}

\begin{figure}[H]
    \centering
    \includegraphics[width=\linewidth]{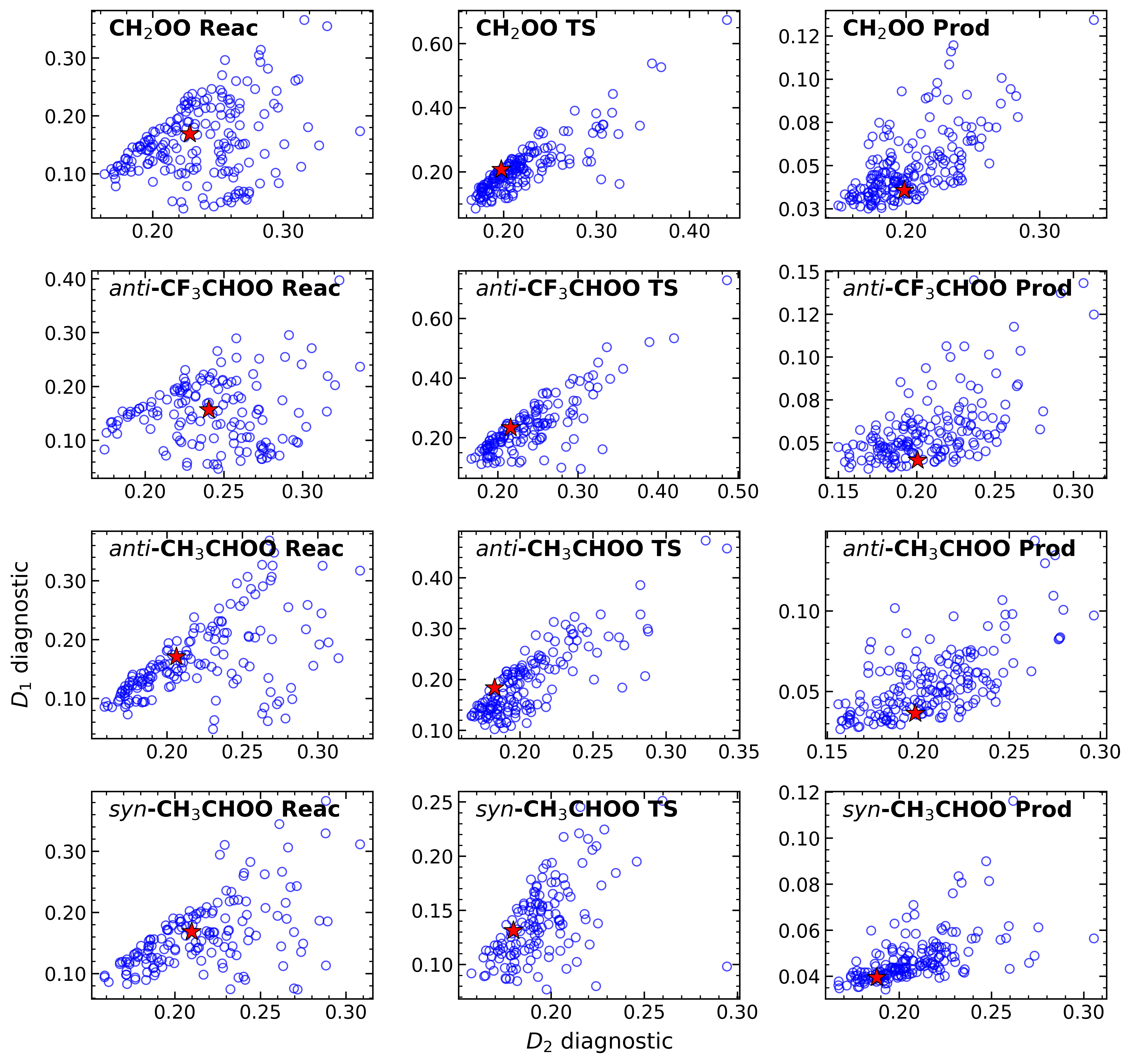}
    \caption{Correlation between the $D_1$ and $D_2$ diagnostics for
      the R (left), TS (middle), and P (right) states of CH$_2$OO,
      $anti$-CF$_3$CHOO, $anti$-CH$_3$CHOO, and $syn$-CH$_3$CHOO (top
      to bottom). Open blue circles represent ensemble structures,
      while red stars indicate the corresponding optimized
      structures.}
    \label{fig:D2_D1}
\end{figure}

\noindent
For most systems and stationary-point configurations, the $T_1$ and
$D_1$ diagnostics show a positive linear correlation (Figure \ref{sifig:T1_D1}), indicating that
they generally provide consistent trends in response to variations in
molecular geometry. By comparison, as shown in Figure \ref{fig:D2_D1} the $D_1$ and $D_2$ diagnostics
exhibit no apparent correlation. These observations highlight that the
diagnostics are not necessarily interchangeable and that a combined
assessment is more informative\cite{matito:2024,matito:2025} than relying on any single diagnostic
to infer MR-character.\\

\subsection{Diagnostics along an Entire Pathway: {\it anti-}CH$_3$CHOO}

\begin{table}
    \centering
    \begin{tabular}{l|c c |ccc|cc}

    \hline
    \multirow{3}{*}{Species} & \multicolumn{2}{c|}{{Energy}} & \multicolumn{3}{c|}{{MR-indicators}} & \multicolumn{2}{c}{{Natural Orb.}}\\
    & \multicolumn{2}{c|}{(kcal/mol)} & {$T_1$}  & {$D_1$} & {$D_2$} & \multicolumn{2}{c}{Occupancy}\\
    & {MP2} & {CASPT2}  &  {($\times 10^{-2}$)} & {($\times 10^{-2}$)} & & {HONO} & {LUNO} \\
    \hline
    {\it anti}-CI   [CI] & 0.0    & 0.0    &  3.9 & 17.8 & 0.21 & 1.92 & 0.09\\
    Methyldioxirane [MD] & -33.6  & -26.0  &  1.5 & 3.8  & 0.20 & 1.92 & 0.08 \\
    IM1             & -22.2  & -13.6  &  2.5 & 8.8  & 0.37 & 1.77 & 0.24 \\
    Acetic acid     [AA] & -125.7 & -117.5 &  1.6 & 5.6  & 0.16 & 1.94 & 0.06 \\
    Geminal diol    [GD] & -97.7  & -94.3  &  1.3 & 4.1  & 0.18 & 1.93 & 0.06 \\
    Methyl formate  [MF] & -108.4 & -100.3 &  1.7 & 5.9  & 0.16 & 1.94 & 0.06 \\
    \hline
    TS1 [CI $\to$ MD]            & 19.1   & 18.4   &  4.2 & 19.3 & 0.19 & 1.93 & 0.07 \\
    TS2 [MD $\to$ IM1]            & 6.2    & 2.7    &  4.6 & 20.1 & 0.57 & 1.52 & 0.47 \\
    TS3 [IM1 $\to$ P1]            & -21.1  & -12.2  &  2.4 & 8.9  & 0.28 & 1.86 & 0.15 \\
    TS4 [IM1 $\to$ AA]            & -22.1  & -13.7  &  2.5 & 9.0  & 0.34 & 1.80 & 0.21 \\
    TS5 [AA $\to$ P1]            & -53.1  & -43.9  &  1.9 & 5.5  & 0.16 & 1.94 & 0.06 \\
    TS6 [AA $\to$ GD]            & -52.2  & -44.5  &  1.8 & 6.8  & 0.16 & 1.94 & 0.06 \\
    TS7 [GD $\to$ P2]            & -52.9  & -46.1  &  1.6 & 4.5  & 0.18 & 1.93 & 0.06 \\
    TS8 [AA $\to$ P2]            & -50.7  & -40.8  &  1.8 & 5.6  & 0.16 & 1.94 & 0.06 \\
    TS9 [IM1 $\to$ MF]            & -19.7  & -13.3  &  2.9 & 12.3 & 0.26 & 1.87 & 0.13 \\
    TS10 [MF $\to$ P3]           & -38.9  & -28.8  &  2.2 & 7.2  & 0.18 & 1.93 & 0.07 \\
    \hline
    \end{tabular}
    \\
    \caption{Energy, MR-indicators and natural orbital populations for
      CH$_3$CHOO {\it anti}-CI unimolecular decomposition pathway. The
      energies are computed with aug-cc-pVTZ basis set for both
      methods, and ($12e,10o$) active space was used for CASPT2. {\it
        anti}-CI structure was used as the reference (zero) of
      energy. The MR-indicators and natural orbital occupancies were
      computed with CCSD/aug-cc-pVDZ. A short name for each
      intermediate is provided in brackets, which were used to
      indicate the species involving a transition state. The
      fragmentation products P1, P2 and P3 indicates CH$_4$ + CO$_2$,
      H$_2$C=C=O + H$_2$O and CH$_3$OH + CO, respectively.}
    \label{tbl:ch3choo}
\end{table}

\noindent
So far, the $T_1$, $D_1$ and $D_2$ diagnostics were discussed only for
the first reactive step. Next, this is extended to the entire
decomposition pathway for {\it anti}-CH$_3$CHOO. The descriptors
considered for all stationary points and TSs connecting them, along
with MP2 and CASPT2 energies, and HONO and LUNO occupancies, are
summarized in Table \ref{tbl:ch3choo}. The structures for the
intermediates and the transition states were those from the previous
study.\cite{MM.anti:2026,anti-github} The energies of the
intermediates and the transition states are computed considering the
respective {\it anti}-CI energies as the reference. Throughout the
reaction pathway, the CASPT2 and MP2 energies differ by a maximum of
8.2 kcal/mol (acetic acid) and 10.1 kcal/mol (TS10) for intermediates
and transition states, respectively. Despite these differences, the
MP2 and CASPT2 energies are strongly correlated ($R^2 = 0.996$) along
the reaction pathway; see Figure \ref{sifig:ch3choo-energy}.  \\

\begin{figure}
    \centering
    \includegraphics[width=\linewidth]{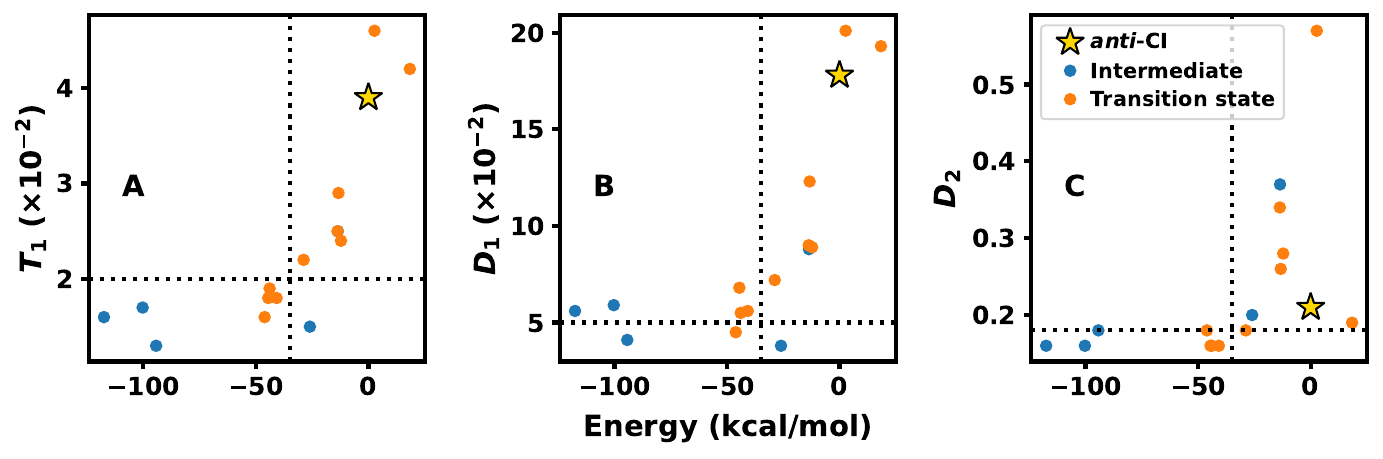}
    \caption{$T_1$ (panel A), $D_1$ (panels B) and $D_2$ (panels C)
      diagnostics versus CASPT2(12$e$,10$o$)/aug-cc-pVTZ energy for
      CH$_3$CHOO {\it anti}-CI decomposition pathway. Each frame is
      divided into four regions, based on diagnostic and energy
      cutoffs ($-35$ kcal/mol). The correlation between diagnostics
      and MP2 energies is shown in Figure \ref{sifig:ch3choo-mp2}.}
    \label{fig:ch3choo-caspt2}
\end{figure}

\noindent
Figure \ref{fig:ch3choo-caspt2} reports the relationship between the
MR-diagnostics $T_1$, $D_1$ and $D_2$ and the CASPT2
(12$e$,10$o$)/aug-cc-pVTZ energy relative to {\it anti}-CI (zero of energy). The same
cutoffs for the diagnostic metrics as mentioned in the methods were
employed. The vertical dashed line at $-35$ kcal/mol corresponds to the energy of the species from where products from IM1 branch off. These dashed lines divide each plot into four
sections. In all panels, two of the quadrants contain neither
TSs nor intermediates; they correspond to high-energy/SR-character (bottom right), and low-energy/MR-character (top
left). The high-energy/MR-character region (top
right) contains the {\it anti}-CI (reactant) and mostly transition
states, whereas the low-energy/SR-character (bottom left)
contains both intermediates and transition states. The only exception
is observed for $D_1$ (panel B) in the low-energy/MR-character
region; however, increasesing the $D_1$ cutoff to 0.08 would resolve this. Similar trends are observed for $T_1$, $D_1$ and $D_2$ vs.  MP2
energy; see Figure \ref{sifig:ch3choo-mp2}. \\

\begin{figure}
    \centering
    \includegraphics[width=0.7\linewidth]{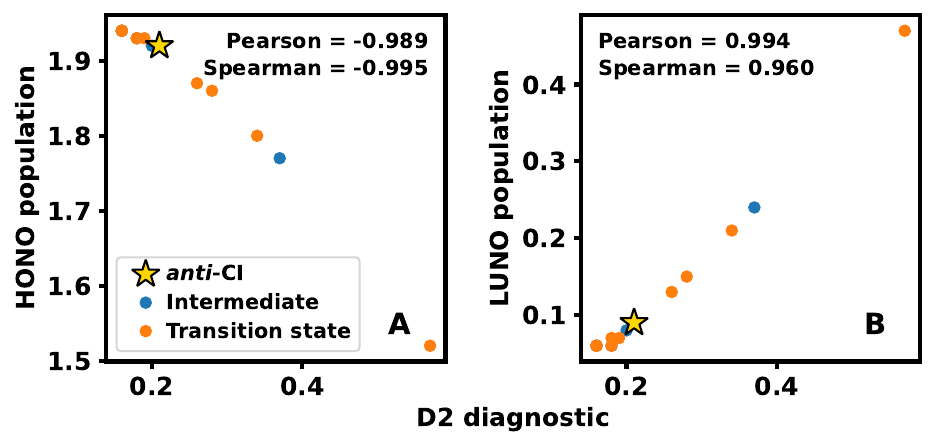}
    \caption{Plot of HONO (panel A) and LUNO (panel B) populations
      vs. $D_2$ diagnostic. The corresponding Pearson and Spearman
      correlations are presented as part of the plot in each panel.}
    \label{fig:ch3choo-orbitals}
\end{figure}

\noindent
The HONO and LUNO populations for the full reaction pathway vs. the
$D_2$ diagnostic are shown in Figure \ref{fig:ch3choo-orbitals}.
Clearly, both the populations show an almost linear correlation
against $D_2$, with negative and positive slopes for HONO and LUNO,
respectively. Quantifying this, both the Pearson's and Spearman's
correlation coefficients are less than $-0.98$ and greater than $0.96$
for HONO and LUNO, respectively. This is consistent with the previously
observed correlations between natural orbital populations and
$D_2$. \cite{matito:2024, matito:2025}\\

\section{Conclusions}
The present study demonstrates that the electronic structure of
Criegee intermediates depends strongly on molecular geometry and
reaction progress. The degree of MR character varies along the
reaction pathway, indicating that the suitability of SR and MR methods
is not uniform across different intermediates and transition
states. The gradual changes observed in all three diagnostics ($T_1$,
$D_1$, and $D_2$) further suggest that the transition between SR and
MR character is continuous rather than sharp.\\

\noindent
Although CCSD(T) and CASPT2 generally provide comparable reaction
energetics, noticeable deviations occur for specific pathways, and
CASPT2 results can depend substantially on the choice of active
space. Since no universally accepted gold-standard method exists
within the MR framework - contrary to CCSD(T) for SR-methods -
combining SR and MR reference data may offer an interesting future
strategy for constructing NN-PESs, particularly when high
accuracy is required across an entire reaction pathway.\\

\noindent
From the perspective of training NN-based PESs two important points
are worth noting. First, stable and robust NN-PESs require energies
and forces at the training stage. Although analytical gradients are
available for several CASPT2 and MRCI variants, their computational
cost and limited implementation across different methodological
variants can complicate their application to training and extensive
explorations of reactive potential energy surfaces. In addition,
training NN-PESs on MR-based data has been found repeatedly to yield
lower-accuracy models although the reasons for this observation are
not yet clear.\cite{MM.criegee:2023,MM.mr:2024} Hence, at present the
most promising approach appears to start from a SR-based NN-PES for
the entire reaction pathway and then use transfer learning to include
MR-effects.\cite{MM.tl:2022,MM.tl:2023}.\\

\noindent
Overall, the present findings suggest that SR methods are preferred
whenever they provide an adequate description, whereas MR methods
should be employed in regions where necessary. A combination of
complementary diagnostics and targeted MR calculations may therefore
provide a practical strategy for describing reaction pathways with
varying degrees of multireference character.\\

\section*{Supporting Information} 
The supporting material includes additional $T_1$ diagnostics, the
correlation between $T_1$ and $D_1$, correlation between MP2 and
  CASPT2 energies, and correlation of $T_1$, $D_1$ and $D_2$
  diagnostics with CASPT2 energies.\\

\section*{Data Availability} 
The reference data associated with the present study will be made
available at at \url{https://github.com/MMunibas/mr-diagnostics} upon
publication of this manuscript. \\

\section*{Acknowledgment}
This work was partially supported by the Swiss National Science
Foundation through grant 200021\_188724, and the University of
Basel.\\


\clearpage

\renewcommand{\thetable}{S\arabic{table}}
\renewcommand{\thefigure}{S\arabic{figure}}
\renewcommand{\thesection}{S\arabic{section}}
\renewcommand{\d}{\text{d}}
\setcounter{figure}{0}  
\setcounter{section}{0}  
\setcounter{table}{0}

\newpage

\noindent
{\bf Supporting Information: Quantum Chemical Diagnostics for
  Reactive Atmospheric Intermediates}

\section{Additional Figures}

\begin{figure}[H]
    \centering
    \includegraphics[width=\linewidth]{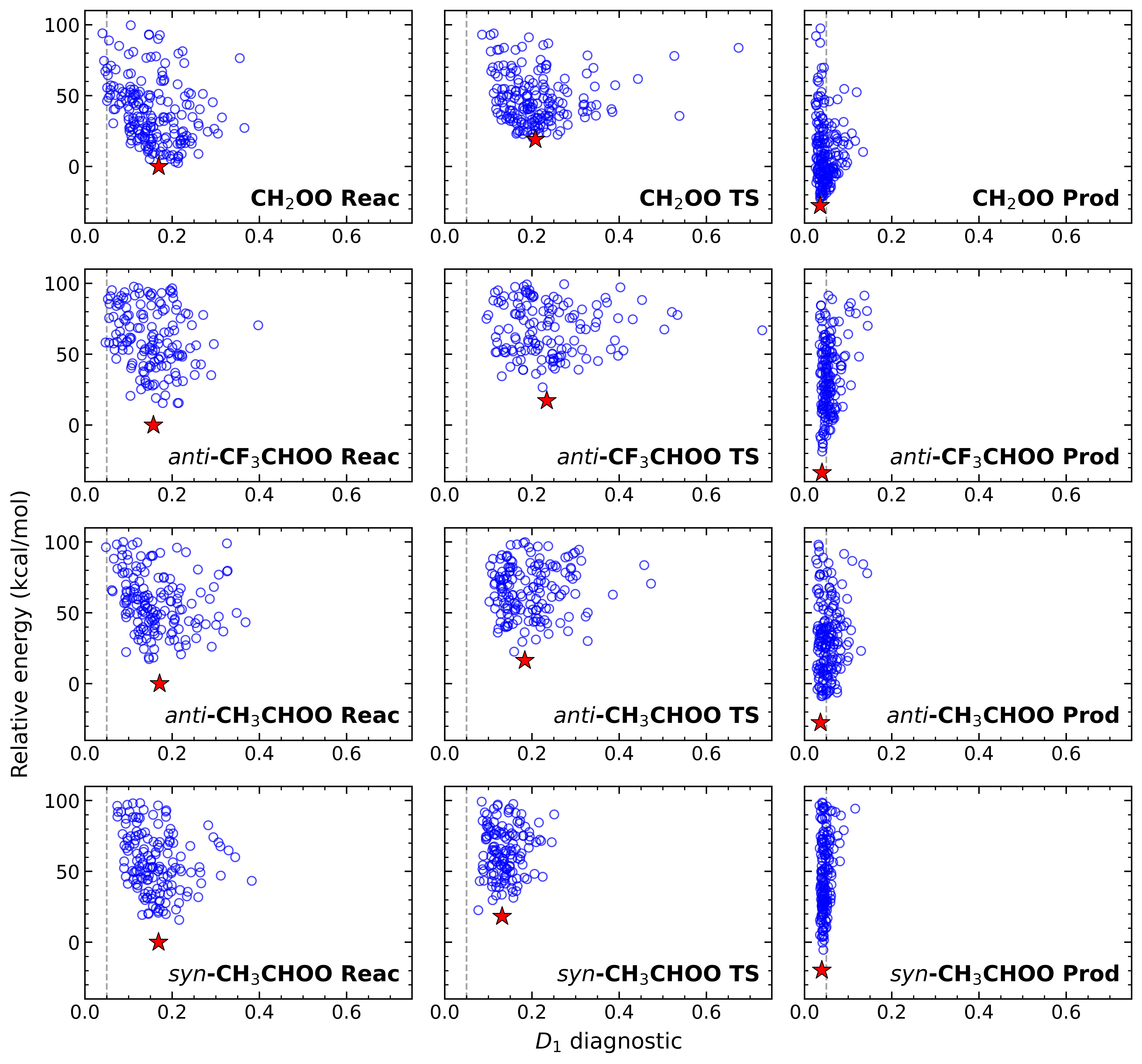}
    \caption{$D_1$ diagnostics versus total energy relative to the
      optimized reactant state: R (left), TS (middle), and P(right)
      for CH$_2$OO, $anti$-CF$_3$CHOO, $anti$-CH$_3$CHOO, and $syn$-CH$_3$CHOO (top to
      bottom).  The red stars are for the optimized structures and the
      open blue circles represent structures from an MD-ensemble (see
      text) with relative energies within 100 kcal mol$^{-1}$ of the
      optimized R structure. The vertical dashed gray line marks the
      threshold value $D_1 = 0.05$, above which pronounced MR-character
      is expected.\cite{janssen:1998}}
    \label{sifig:D1_energy}
\end{figure}

\begin{figure}[H]
    \centering
    \includegraphics[width=\linewidth]{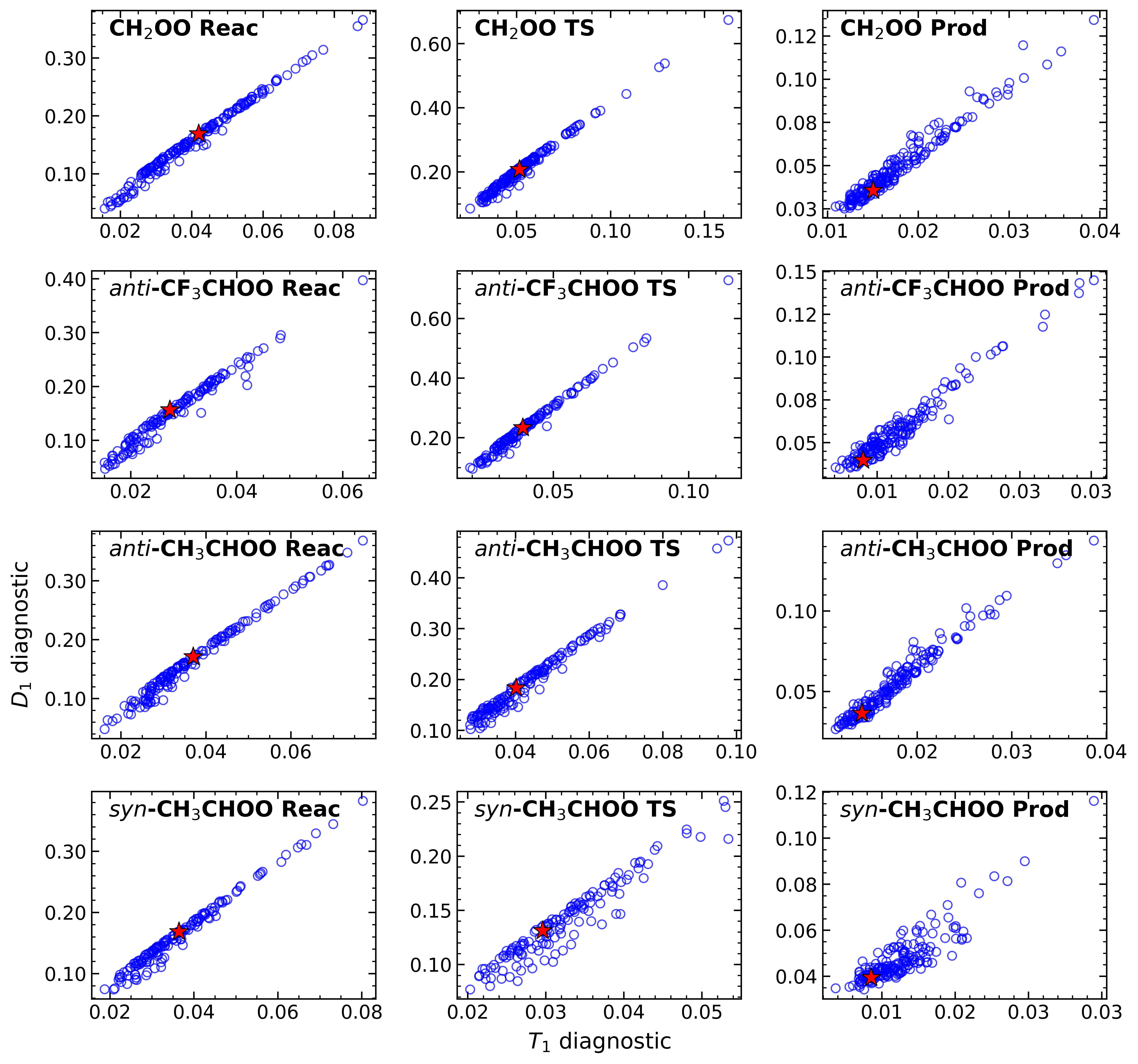}
    \caption{Correlation between the $T_1$ and $D_1$ diagnostics for
      the R (left), TS (middle), and P (right) states of CH$_2$OO,
      $anti$-CF$_3$CHOO, $anti$-CH$_3$CHOO, and $syn$-CH$_3$CHOO (top to bottom). Open
      blue circles represent ensemble structures, while red stars
      indicate the corresponding optimized structures.}
    \label{sifig:T1_D1}
\end{figure}
\clearpage
\begin{figure}
    \centering
    \includegraphics[width=0.5\linewidth]{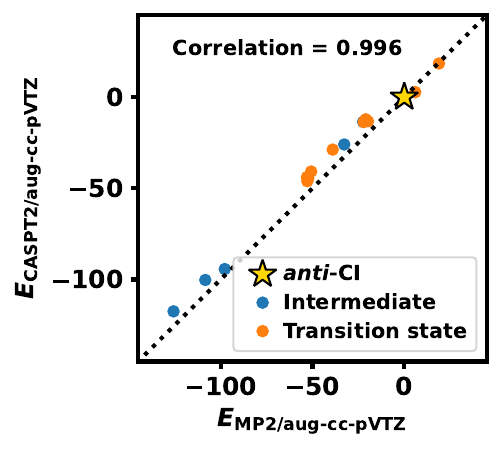}
    \caption{MP2 vs CASPT2 energies for the entire {\it anti-}CH$_3$CHOO unimolecular decomposition pathway. The energies feature $R^2 = 0.996$.}
    \label{sifig:ch3choo-energy}
\end{figure}

\begin{figure}
    \centering
    \includegraphics[width=\linewidth]{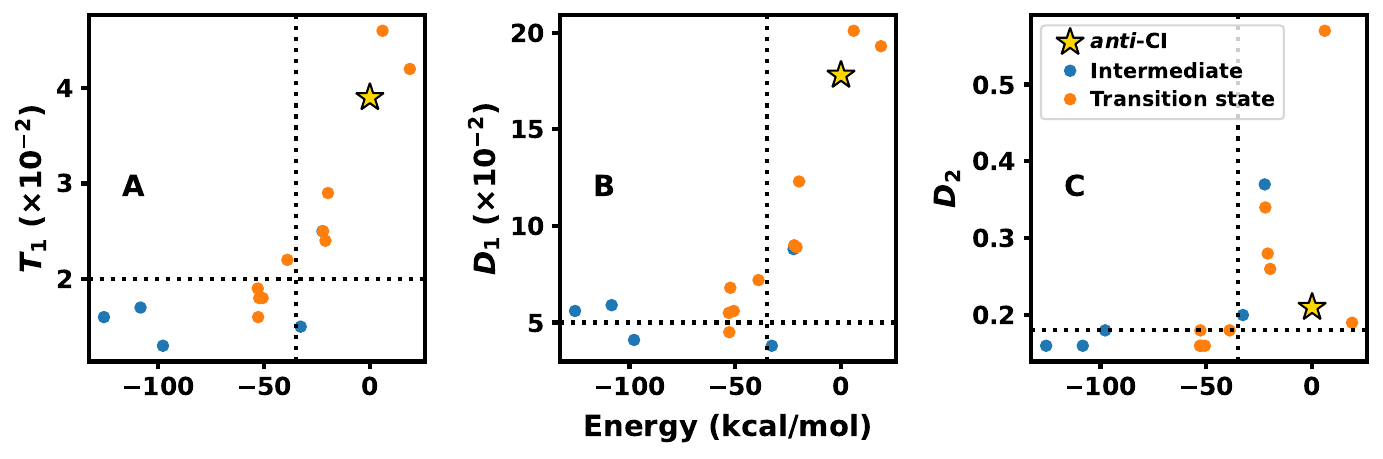}
    \caption{$T_1$ (panel A), $D_1$ (panels B) and $D_2$ (panels
      C) diagnostics versus MP2/aug-cc-pVTZ
      energy for CH$_3$CHOO {\it anti}-CI decomposition
      pathway. Each frame is divided into four regions, based on a
      diagnostic and energy cutoffs ($-35$
      kcal/mol).}
    \label{sifig:ch3choo-mp2}
\end{figure}

\bibliography{refs.clean}

\end{document}